# All-Fiber Ring-Cavity for Frequency Stability Transfer at 1.55 µm

**Pierre Grüning, Amine Chaouche-Ramdane, Karim Manamanni, Thinhinane Aoudjit, Vincent Roncin[*], and Frédéric Du-Burck**

*Laboratoire de Physique des Lasers, UMR CNRS 7538, Université Paris 13, Sorbonne-Paris-Cité, 99 av. J.-B. Clément, 93430 Villetaneuse, France*
**Corresponding author: vincent.roncin@univ-paris13.fr*

**A compact set-up for transferring the stability of a metrological frequency reference at 1.55 µm is described. One mode of a fiber-ring cavity is frequency locked onto the reference. The stability transfer is achieved by locking an extended cavity diode-laser, tunable over 100 nm onto one cavity mode. Once locked, this tunable laser exhibits a relative frequency stability close to $10^{-12}$ for integration times from 1 s to 3000 s (minimum of $6\ 10^{-13}$ at 10 s). We show that this stability limitation is due to polarization fluctuations sensitivity of fiber optic components. Using a second cavity, the frequency stability transfer over 58 nm is demonstrated at a level of $4\ 10^{-12}$. Associated to a local frequency reference and with an efficient acoustic and thermal insulation, this compact set-up is intended for embedded metrological applications.**

## 1. Introduction

High Finesse optical cavities for laser frequency noise reduction are extensively used in the fields of metrology, spectroscopy, sensor applications, etc. [1]. The fundamental limit to the frequency stability of those cavities is usually imposed by the thermal noise. In the case of Fabry-Perot cavities, it is found to be of the order of $10^{-16}$ for 1 s of integration time [2,3]. In metrology, such stable cavities can also be used for frequency stability transfer from an optical reference to a laser source [4]. One mode of the cavity is frequency locked to the reference and the frequency stability transfer is achieved by locking the optical frequency of a tunable laser onto another mode of the stabilized cavity. The stability is transferred from the reference to a distant wavelength into the tunability range of the laser. This scheme which is simpler than a frequency comb is attractive for metrological frequency synthesis chain implementation [5,6] and frequency stabilization over a wide range of wavelengths [7]. The beat-note between two tunable lasers, frequency locked onto the same cavity leads to produce ultra-stable frequencies ranging from microwaves to terahertz [8], required for instance in satellite communications, radar or imaging applications [9,10]. This approach allowing the lock of several lasers onto the same cavity is also of great interest for coherent optical communications [11].

In a previous work, we have demonstrated the transfer of the frequency stability of a Distributed Feed Back semiconductor laser (DFB) locked onto a HCN molecular transition at 1549 nm using a commercial confocal cavity associated with an External-Cavity-Diode-Laser (ECDL) [12]. We achieved the frequency stability transfer over 7 nm with a relative frequency stability of $10^{-10}$ (20 kHz) at 1s. This value was obtained by measuring the beat note between an ultra-stable optical reference at 1542 nm and the ECDL locked onto the transfer cavity at the same wavelength. It has been assumed, and confirmed in the present paper, that the measured stability was essentially limited by the frequency lock of the DFB laser onto the Doppler-broadened transition of HCN detected in linear absorption whose width is about 500 MHz.

We propose in this paper an original optical fiber-based set-up dedicated to the frequency stability transfer into a wide frequency range in the 1.55 µm region. This device is dedicated to be implemented into a compact and transportable metrological subsystem. It is based on an all-fiber ring-resonator associated with a conventional telecom ECDL which is frequency locked onto one mode of the cavity. The tunability of the ECDL is 100 nm around 1.55 µm and the cavity is stabilized onto a metrological reference at 1542 nm.

In the following, we first describe the all-fiber set-up used for frequency stability transfer. We then study the stabilities of the cavity mode frequency locked onto the reference and of the ECDL frequency locked onto a cavity mode. Our analysis shows that the long term stability is essentially limited by polarization fluctuations in the fibers. For demonstrating the ability of the stability transfer over a wide frequency range, we use a second transfer cavity, already characterized in a previous work [12]. Both cavities are locked onto the same optical reference. Using this configuration, we achieve a frequency stability transfer over 58 nm, the ECDL frequency stability being in the range of $10^{-12}$ in relative value.

## 2. The all-fiber ring-cavity for stability transfer

The detailed configuration of the all-fiber ring cavity is depicted in Fig. 1. The cavity is composed of Single Mode Fiber (SMF) based standard telecom components. Its length is 12.5 m. The Free Spectral Range (FSR) is 16 MHz. The mode linewidth is 800 kHz corresponding to a finesse of 20 which results essentially from the use of a 10/90 optical coupler. Beams from the ECDL and the metrological reference are coupled into the cavity and propagate in the ring in opposite directions. Two circulators are used to extract them from the cavity.

The length of the cavity is controlled by a piezoelectric ring actuator (PZT) with a diameter of 6.6 cm around which 25 turns of fiber are spooled. A polarization controller fixes the polarization state in the cavity. The mechanical stresses imposed on the fiber, in particular by the polarization controller, leads to a slight birefringence (typically $10^{-6}$) resulting in the detection of two families of modes with slightly different FSRs (about 16 Hz), each of them associated with a main polarization state of the cavity. The cavity acts as a polarization discriminator by separating the input polarization along its two main polarization states. A second polarization controller is placed at the cavity input connected to the ECDL. The two polarization controllers are adjusted in order to excite only one family of cavity modes.

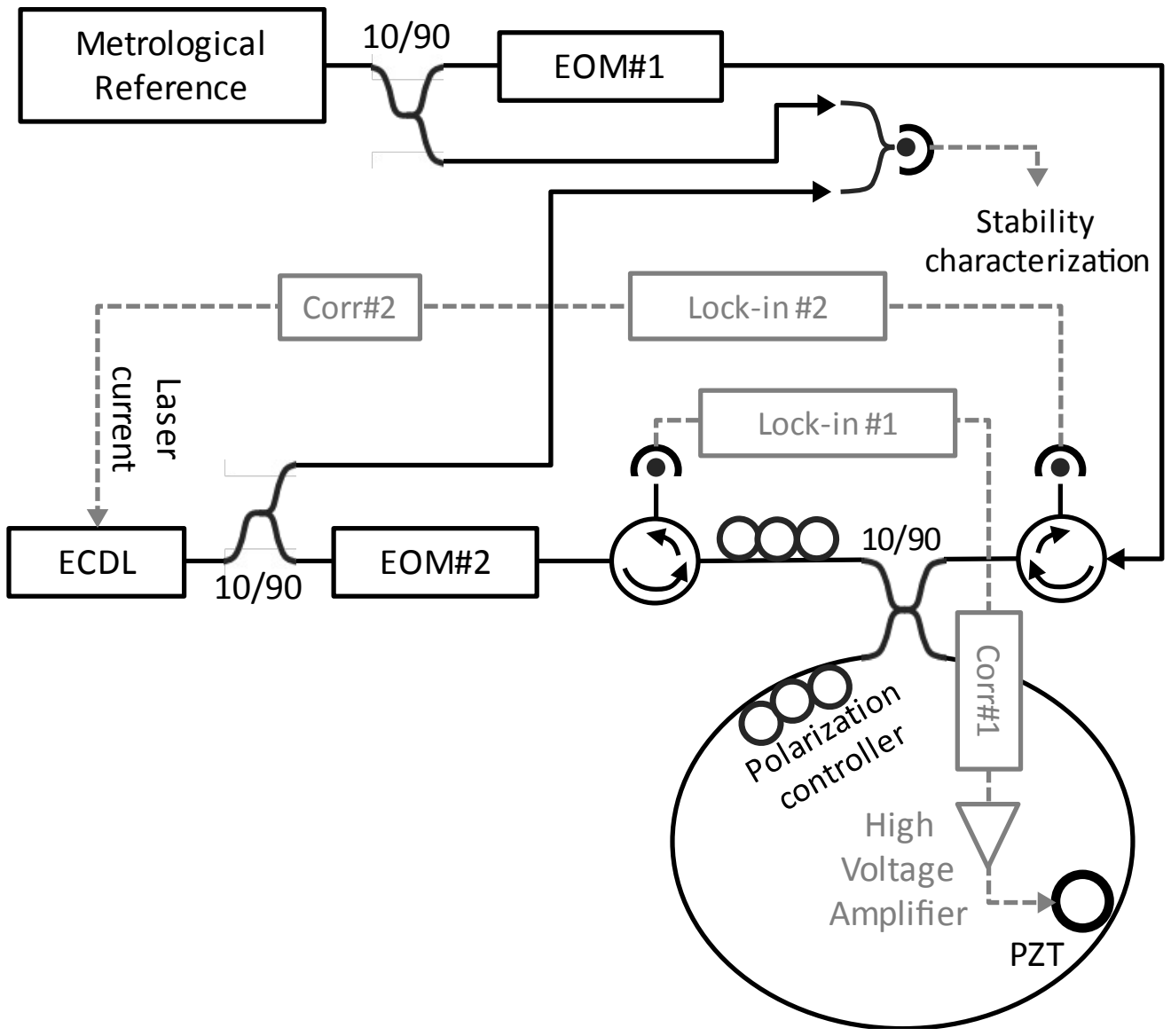

Fig. 1. Experimental design of the ring cavity composed of telecom 1.55 µm fibered components: ECDL, EOM, optical circulators, couplers, polarization controllers, photodiodes. In dashed grey, electronics for the frequency stabilization of the ECDL and of the transfer cavity.

The sensitivity to the acoustic and thermal environment is reduced by enclosing the entire cavity in a home-made wooden box covered with polystyrene. The metrological reference used for the stability characterizations of the transfer cavity is provided by LNE-SYRTE (Observatoire de Paris). This is a single-frequency Erbium-doped fiber-laser emitting at 1542.13 nm (channel 44 of WDM ITU-T grid 13) stabilized onto an ultra-stable Fabry-Perot cavity [13]. For long term stability, it is referenced onto a hydrogen-maser ensuring stability better than $10^{-13}$ until 10000 s of integration time. The laser is transferred to our lab through a 43 km long optical fiber [14,15] and a local laser is phase locked onto this reference.

The ECDL, locked onto the fiber ring cavity in order to realize the frequency stability transfer, is a standard Telecom tunable laser (TUNICS-OM/Photonetics) supplied by a low-noise current source (Laserlabs). In those conditions, its linewidth corresponding to the white frequency noise contribution was demonstrated to be smaller than 100 kHz [12].

The metrological reference is modulated at 12 kHz with a phase modulation index of about 2 by a Lithium-Niobate phase-modulator (IXBLUE/Photline) (EOM#1) before being injected into the cavity. Its optical power at the cavity’s input is about 2 dBm. The signal reflected by the cavity is detected with a photodiode and demodulated by a locking (Lock-in#1). The correction signal applied to the PZT for locking the frequency of one cavity mode onto the reference is generated by a Proportional-Integral corrector (Corr#1) followed by a high-voltage amplifier. The maximum correction bandwidth is limited by the resonance of PZT ring actuator (15 kHz) at about 1,6 kHz. The ECDL is modulated at 60 kHz with a modulation index of about 2 by a second Lithium-Niobate phase-modulator (EOM#2) and injected into the cavity in the opposite direction with an optical power of about 0 dBm. The error signal for the lock of the ECDL frequency onto a cavity mode is detected with a second photodiode and demodulated by a second lock-in amplifier (Lock-in#2). The correction signal obtained from a Proportional-Integral corrector (Corr#2) is added to the laser current. The correction bandwidth is 3.2 kHz.

First, we measure the limitation of the stability measurement due to optoelectronic locks of the cavity onto the reference and the ECDL onto a cavity mode. For this, we lock the ECDL onto a cavity mode nearby the reference and we measure the stability of the beat note between the reference and the ECDL. The frequency of the beat note obtained from a 10 GHz bandwidth photodetector is measured by a frequency counter (Agilent 53132A -225 MHz – Universal Counter) operating in $\Pi$-type configuration [16]. Fig. 2(a) shows Allan deviation of this beat note.

When the cavity is not locked to the metrological reference, the ECDL frequency locked to the cavity mode shows a stability varying in $\tau^{+1}$ for integration times higher than 0.1 s corresponding to a linear drift of the cavity of 200 kHz/s.

Once the cavity is locked onto the metrological reference, a significant improvement of its frequency stability is observed. However, the stability remains well above the fundamental stability levels imposed by the thermal noise in optical fiber, calculated to be $1\ 10^{-15}$ for our cavity [17] and by the shot noise corresponding to an optical power of 0.1 mW ahead of the photodiode, which is estimated at $6\ 10^{-13}$.

At short term, the Allan deviation follows a decrease in the form of $1.5\ 10^{-12} \times \tau^{-1/2}$ and reaches $10^{-12}$ (200 Hz) for an integration time of 2 s. This behaviour is attributed to the fact that in our setup, the correction is limited by the measurement noise, in particular, the noise introduced by the lock-in amplifiers (EG&G Princeton Applied Research Model 5209 Phase Lock-in Amplifier). The dominant noise source attributed to the second lock (ECDL/fiber-cavity) is a white noise of about 500 $\mu V/\sqrt{Hz}$ measured at the output of the lock-in amplifier which leads to a frequency noise of 185 $Hz/\sqrt{Hz}$ (the slope of the error signal is 2.7 µV/Hz). One deduces a relative Allan deviation of $7\ 10^{-13} \times \tau^{-1/2}$ slightly smaller than the experimental value.

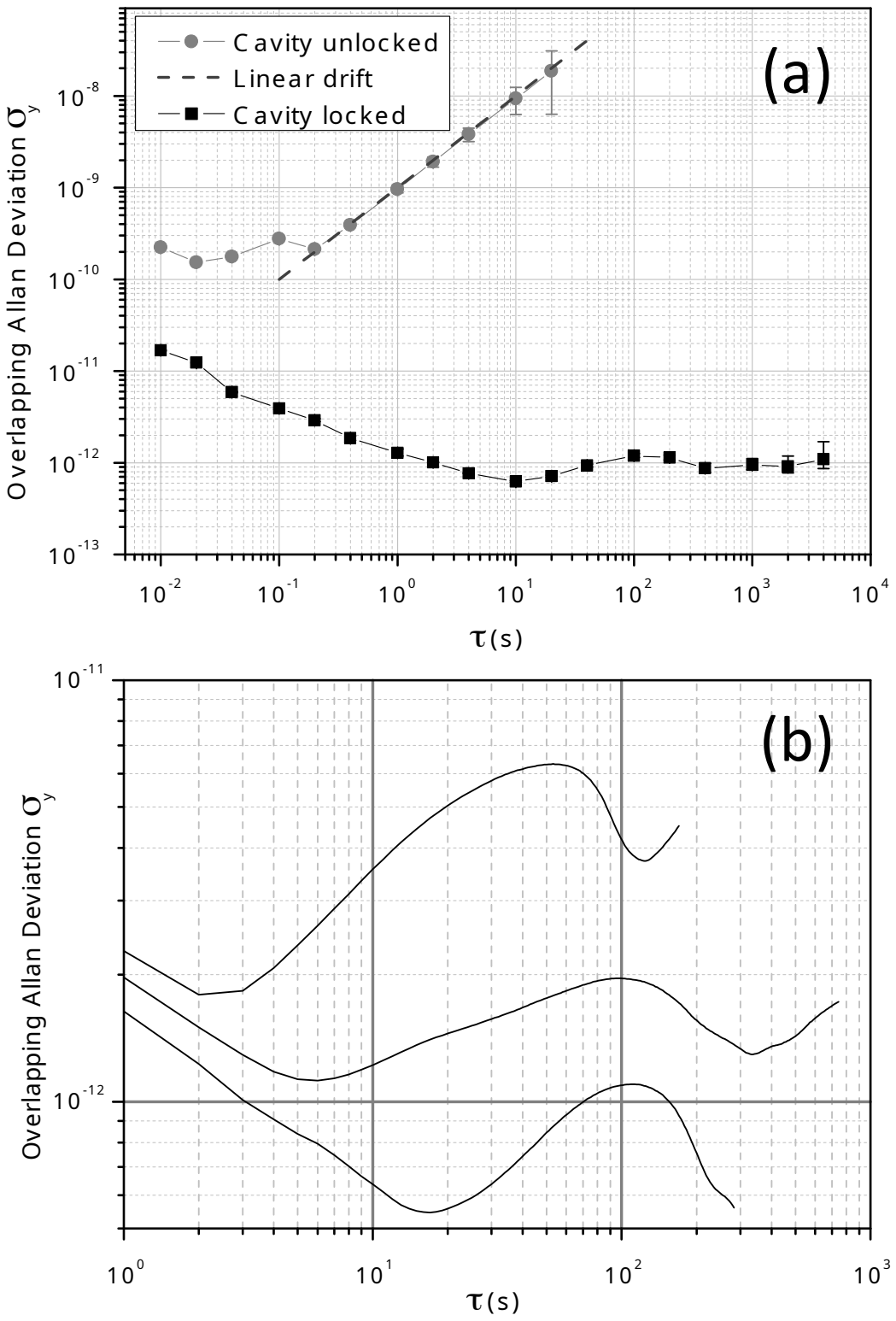

Fig. 2. (a) Relative frequency stability of the fiber cavity. The Grey curve shows the free cavity stability and the black curve shows the cavity stability locked onto the reference. (b) Three different curves for the cavity locked, showing the variability of the measurements.

Between 1 s and 4000 s, the Allan deviation reaches a limit and remains close to $10^{-12}$ with a minimum value of $6\ 10^{-13}$ measured for an integration time of 10 s. This result was obtained during the night in particularly stable thermal and acoustic conditions. Nevertheless, we obtained less stable measurements in the daytime with a stability variability presented in Fig.2 (b). Three different curves have been measured at different moments of the same day. Some “bumps” are observed corresponding to oscillations with periods between 50 s and 200 s.

The analysis of the setup leads to attribute this behaviour to polarization effects essentially introduced by the EOMs. The tunable laser, the 10/90 coupler and the EOM are all polarization maintaining (PM) fiber components which ensures a linear polarization aligned with one main axis of the modulator. Nevertheless, in practice residual misalignment and ellipticity of the polarization still remain. The differential polarization extinction ratio (DPER) at the EOM input is about 25 dB [18]. This polarization modulation may be highlighted by placing a polarizer at the output of the EOM to analyse the polarization. An amplitude modulation is then observed at the phase-modulation frequency. The magnitude of this effect is highly sensitive to the EOM temperature because of the temperature sensitivity of the modulator optical length. In case of a linear temperature drift, the variation is periodic [19, 20], the period corresponding to a phase shift of $2\pi$ between the main axis of the modulator. For EOMs used in our setup, we measure an oscillation period of 0.85 °C in good agreement with the value of 0.96 °C computed from the EOM characteristics.

Although there is no polarizer in the set-up, any component located after the EOM presenting polarization-dependent losses (PDL) converts this polarization modulation into residual amplitude modulation (RAM) leading to an offset added to the detected error signal which is sensitive to EOM temperature [21]. This temperature dependent offset leads to frequency fluctuations of the correction set point. For a DPER of 25 dB at the EOM’s input and a PDL of 0.1 dB (typical value for our fiber couplers and circulators), the computed relative amplitude of the frequency shift is $3\ 10^{-12}$.

A second effect related to the polarization sensitivity of the fiber cavity also limits the frequency stability. We pointed out above that the cavity is slightly birefringent and behaves like a polarization discriminator. For a nonlinear polarization at the cavity input not aligned with the main axes of the cavity, a distortion of the detected signal at the cavity output appears. This is caused by a phase modulation with different modulation indices along the two EOM axes. This effect is illustrated in Fig. 3 (a). The polarization at the input of the cavity is adjusted to have a strong ellipticity and a strong misalignment. The resulting distortion leads to an offset of the zero-crossing frequency of the detected signal.

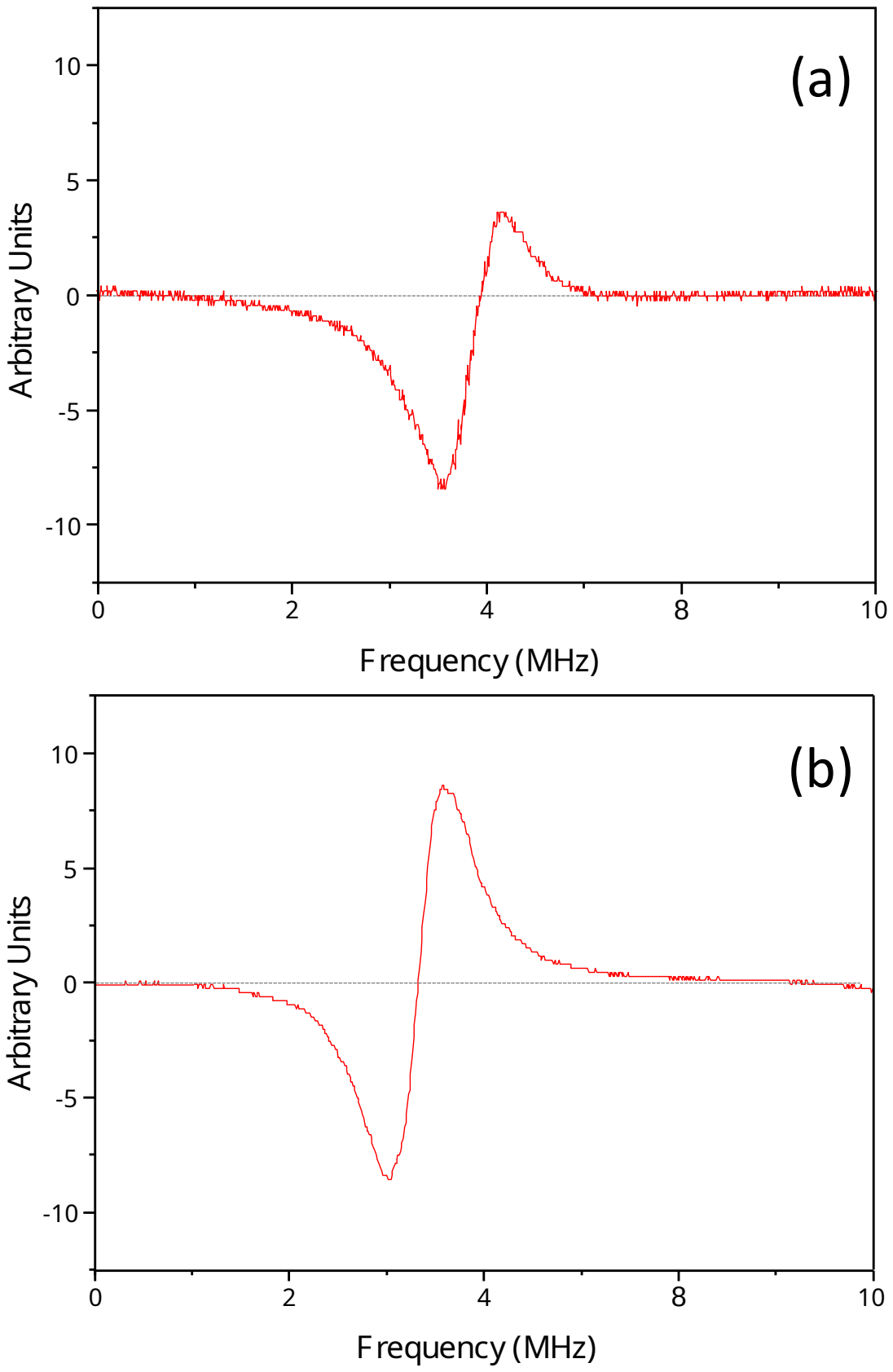

Fig. 3. Detected signal recorded at the cavity output for an elliptic polarization at the cavity input. The two signals correspond to the two families of modes.

In practice, polarizations are adjusted in order to minimize this effect by means of the polarization controllers (Fig. 3 (b)). However, as for the previous effect (RAM due to polarization modulation), the temperature fluctuations of the EOMs cause polarization state fluctuations at the cavity input, resulting in a distortion of the detected signal and the shifting of its zero-crossing frequency. The relative frequency shift due to this effect computed with our experimental parameters is found in the $10^{-12}$ range.

Finally, polarization rotations are observed in our set-up, independently of the EOMs. We have measured up to 8 degrees of rotation during 90 hours. Those polarization fluctuations may also lead to signal distortions resulting in relative frequency fluctuations of a few $10^{-12}$.

The analysis of the polarization effects shows that they result ina limitation of the frequency stability which is in particular sensitive to the temperature of modulators. The computation of those effects in our set-up leads to relative frequency instabilities in the range of $10^{-12}$ consistent with the stability curves dispersion measured in a thermally disturbed environment depict in Fig. 2(b) (three curves obtained at different times of the day).

## 3. Demonstration of frequency stability transfer

Once locked to a reference, the fiber cavity offers the possibility of transferring its frequency stability to an ECDL over a wide range of wavelength. For the stability transfer characterization, we implemented a scheme with a second cavity, both cavities being locked onto the same metrological reference (Fig. 4). A second ECDL is then locked onto the second cavity at the same wavelength as the first one. The stability degradation introduced by the transfers along the two cavities is supposed to be a function of the frequency shift between the reference and the ECDLs locked onto the cavities. This stability degradation is deduced from the measurement of the beat note of both ECDLs.

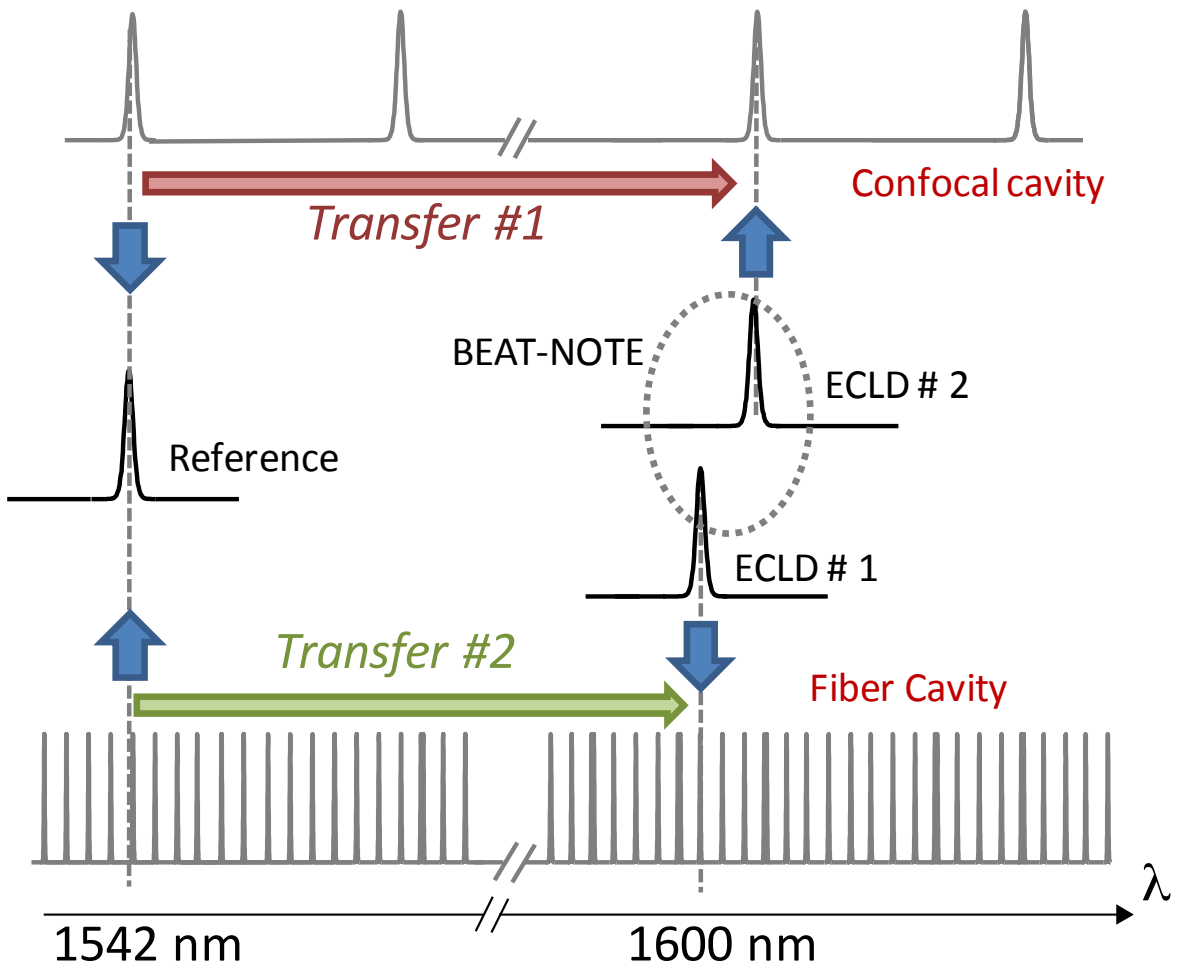

Fig. 4. Principle of the frequency stability transfer characterization with two optical cavities. Both cavities are locked onto the same metrological reference and each ECDL is locked onto its own cavity. The beat-note between ECDLs characterizes the transfer of frequency stability.

The second cavity is a commercial 5 cm-long confocal Fabry-Perot cavity (Thorlabs SA200) described and characterized in [12]. Its free spectral range (FSR) is 3 GHz and its resonance width is 5 MHz (finesse of 600). It is stabilized onto the optical reference at 1542 nm with a correction bandwidth of about 15 Hz.

Two ECDLs, each of them having its frequency locked onto its own cavity, operate the two frequency stability transfers (Transfer#1 and Transfer#2). The aim of this measurement is to detect eventual degradations of the frequency stability associated to the transfer over a wavelength range of several tens of nm. The sensitivity of this measurement is limited by the frequency stability of the cavities locked onto the reference and of the ECDLs locked onto a cavity mode (named in the following intrinsic sensitivity of the cavities).

It must be emphasized that with this approach, we are not limited by the stability of a second frequency reference as it was the case in [12]. On the other side, this technique gives access to the total transfer degradation due to both cavities without distinguishing the contribution of each of them. Besides, the correlated perturbations of cavities could be hidden by some eventual compensation effects. Nevertheless, the cavities being based on very different designs, we assume that this is not the case.

The intrinsic sensitivity of each cavity is reported in Fig 5. Both stabilities are measured from the beat note between the ECDL frequency locked to a cavity mode at 1542 nm and the reference. In this configuration, the degradation induced by the transfer is not taken into account. So, the Allan deviations associated to the ECDL locked onto the fiber cavity already presented in Fig. 2 is reproduced in Fig. 5 (wine circles). The Allan deviation associated to the ECDL locked onto the confocal cavity obtained under the same experimental conditions is also plotted (black squares). Moreover, the quadratic sum of the two previous measurements is also plotted (dashed line) in order to depict the limitation of the set-up using both cavities for the characterization of the transfer.

The characteristics of the two cavities look different. The resonance linewidths of cavities being different, the fiber cavity exhibits a frequency conversion five times higher than the confocal one, leading to a smaller sensitivity to detection noise. Consequently, the confocal cavity is less stable than the fiber one in short term. For integration times smaller than 10 s, Allan deviation of the confocal cavity stability can be approximately modelled by $4\ 10^{-12} \times \tau^{-1/2}$. A floor at $6\ 10^{-13}$ is reached at 100 s and a positive slope is observed for integration times greater than 400 s. As already mentioned, the stability of the fiber cavity is limited in long term by its high sensitivity to thermal environment. As also noted above, the behaviours of both cavities being different, it is assumed that the effects of correlated perturbations applied to both cavities do not compensate.

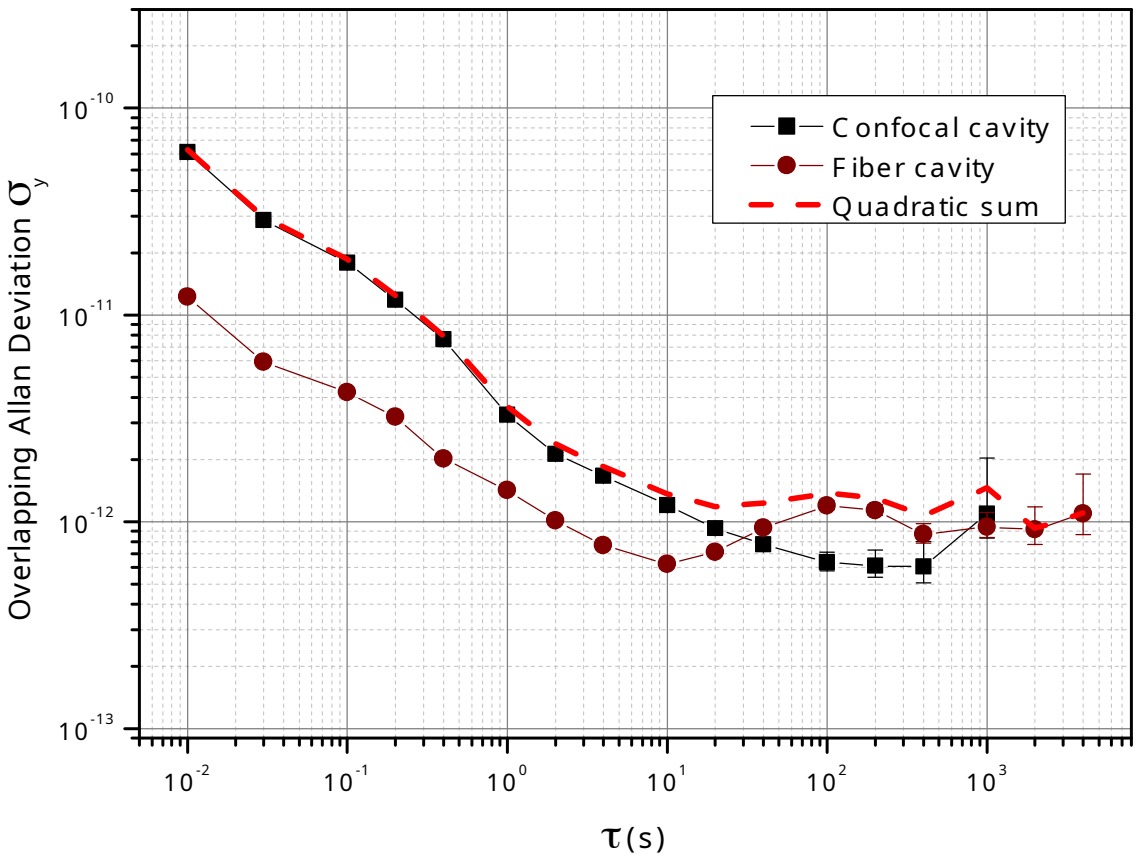

Fig. 5. Intrinsic sensitivity of the cavities: wine circles, the fiber cavity; black squares, the confocal cavity; dashed line is the quadratic sum of both cavities instabilities.

In the transfer experiment (Fig. 4), the metrological reference wavelength is 1542 nm and the tunability range overlapping of the ECDLs is from 1524 nm to 1600 nm. It follows that the demonstration of the frequency stability transfer is possible over 1542 nm-1524 nm = 18 nm on one side of the reference and over 1600 nm-1542 nm = 58 nm on the other side. Fig. 6 shows the Allan deviations of beat-notes between the ECDLs corresponding to equivalent stability transfers of 0 nm (both ECDLs close to the metrological reference), 18 nm (beat-note at 1524 nm), 30 nm (beat-note at 1572 nm) and 58 nm (beat-note at 1600 nm). The quadratic sum depicting the frequency stability limit deducted from the analysis of Fig. 5 is also reported in Fig. 6 as a technical limit corresponding to the stability of both cavities.

For integration times smaller than 10 s, a large dispersion of the stability curves is observed. It is attributed to the variability of the different settings when changing the wavelength of the experiment. Actually our experiment does not allow better repeatability conditions, since the optical power of the ECDL is highly variable with the wavelength (more than 3 dB in the range 1500-1600 nm). As mentioned above, the dominant noise is due to the lock-in amplifiers. Consequently, the signal to noise ratio of the error signal changes for measurements at different wavelengths. This limits the rigorous characterization of the transfer of the frequency stability. However, our experiment demonstrates the ability of a frequency transfer over several tens of nanometres with a relative frequency stability better than $10^{-11}$.

The long-term acquisition shown in Fig. 6 performed at 1600 nm corresponds to a transfer of 58 nm. For integration times between 2 s and 200 s, the curve remains below $3\ 10^{-12}$. This value is slightly above the intrinsic limit of the cavities, but it must be emphasized that the stability remains in the range of $10^{-12}$ as it is the case for the stability measurements in the daytime (inset in Fig. 2).

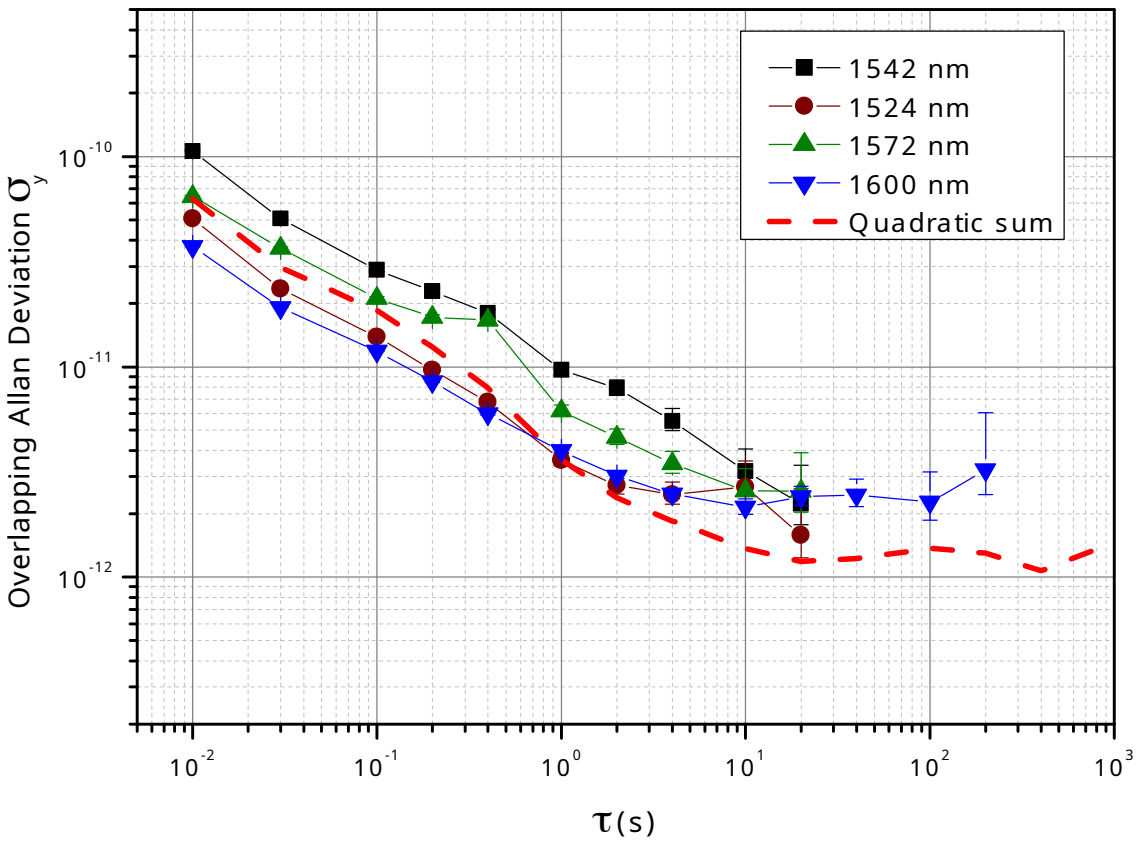

Fig. 6. Demonstration of frequency stability transfer. Measurements are obtained from two ECDLs locked onto their own cavity (the ring-fiber cavity and a commercial confocal cavity). Both cavities are locked onto the same metrological reference at 1542 nm. Black squares: transfer over 0 nm; wine circles: transfer over 18 nm; green up triangles: transfer over 30 nm; blue down triangles: transfer over 58 nm. The dashed line is the limitation of sensitivity introduced by the cavities without transfer reported from Fig. 5.

## 4. Conclusion

In this paper, we have presented an original all-fiber ring-cavity at 1.55 µm, robust, stable and compact, allowing the transfer of the frequency stability of a metrological reference over a wide wavelength range. Associated with an ECDL driven by an ultra-low noise current source, we have demonstrated the achievement of a tunable metrological source of less than 100 kHz linewidth, with a frequency stability of a few $10^{-12}$ for integration times above 1 s, over a tuning range of 100 nm with a step of 16 MHz.

We have shown that the cavity stability was essentially limited by several effects related to polarization fluctuations and polarization modulation. This highlights the importance of a better control of polarization in the set-up through the thermal stabilization of the phase modulators and a more efficient thermal and acoustical isolation of the cavity.

Our measurements of frequency stability transfer involving the fiber cavity and the confocal cavity confirm that the $10^{-10}$ stability obtained in the reference [12] was limited by the frequency reference based on the detection of HCN line broadened by Doppler effect and not by the cavity.

Finally, this set-up based on telecom components is compliant with embedded applications and could lead to the realization of a fully transportable prototype. For this purpose, it can be pointed out that one mode of the fiber cavity could be locked onto a molecular transition. For instance, it is shown that stability levels in the $10^{-13}$ range over 100 s could be achieved by using as optical frequency reference a transition of $C_2H_2$ detected in cell with the saturated absorption technique [22]. The cavity could also be used for optical filtering, for instance to reduce a laser linewidth [23].

**Funding.** This work was supported by the LABEX Cluster of Excellence FIRST-TF (ANR-10-LABX-48-01), within the Program "Investissements d'Avenir” operated by the French National Research Agency (ANR).

**Acknowledgment**. We thank Yenista Optics for kindly providing all ECDLs, Morgan Advanced Materials for kindly providing piezoelectric tubes and P.-E. Pottie, W.-K. Lee, Y. Le Coq and R. Le Targat from LNE-SYRTE, A. Amy-Klein, N. Quintin and O. Lopez from LPL for the provision of the metrological reference.